\documentclass[conference,compsoc]{IEEEtran}

\usepackage{graphicx}
\usepackage{float}
\usepackage{amsmath}
\usepackage{booktabs}
\usepackage{multirow}
\usepackage[dvipsnames, svgnames]{xcolor}
\usepackage{pdfpages}
\usepackage{filecontents}
\usepackage{hyperref}
\usepackage{svg}
\usepackage{xspace}
\usepackage{subcaption}
\usepackage{tabularx}
\usepackage{enumitem}

\usepackage{listings}
\usepackage{xcolor}

\definecolor{codegreen}{RGB}{35,125,70}
\definecolor{codeblue}{RGB}{35,85,165}
\definecolor{codepurple}{RGB}{135,55,145}
\definecolor{codegray}{RGB}{110,110,110}

\lstdefinelanguage{GhidraPCode}{
    morekeywords={
        IMARK,LOAD,STORE,COPY,BRANCH,CBRANCH,
        BRANCHIND,CALL,CALLIND,RETURN,
        MULTIEQUAL,INDIRECT,
        SUBPIECE,PIECE,INT_ADD,INT_SUB,
        INT_XOR,INT_AND,INT_OR,
        INT_LEFT,INT_RIGHT,INT_SRIGHT,
        INT_EQUAL,INT_NOTEQUAL,
        BOOL_AND,BOOL_OR,BOOL_NEGATE,
        zext,sext,sborrow,scarry,
        goto,if,return
    },
    sensitive=true,
    morecomment=[l]{//},
    morestring=[b]"
}

\lstdefinestyle{pcode}{
    language=GhidraPCode,
    basicstyle=\ttfamily\scriptsize,
    keywordstyle=\color{codeblue}\bfseries,
    commentstyle=\color{codegreen},
    stringstyle=\color{codepurple},
    numberstyle=\tiny\color{codegray},
    numbers=left,
    numbersep=4pt,
    breaklines=true,
    breakatwhitespace=false,
    columns=fullflexible,
    keepspaces=true,
    showstringspaces=false,
    tabsize=2,
    frame=single,
    framerule=0.3pt,
    rulecolor=\color{codegray!40},
    xleftmargin=1pt,
    xrightmargin=1pt,
    aboveskip=5pt,
    belowskip=5pt
}

\lstdefinestyle{csource}{
    style=pcode,
    language=C,
    keywordstyle=\color{codeblue}\bfseries,
    commentstyle=\color{codegreen},
    numbers=left
}

\newcommand{\thesystem}{MatterProbe\xspace}
\newcommand{\algo}{\thesystem}

\newcommand{\mynote}[2]{%
    \fbox{\bfseries\sffamily\scriptsize{#1}}
    {\small\textsf{\emph{#2}}}
}

\newif\ifreviewcomments
\reviewcommentsfalse

\newcommand{\kevin}[1]{%
    \ifreviewcomments
        \textcolor{red}{\mynote{Kevin}{#1}}
    \fi
}

\newcommand{\eg}{{\em e.g.,}\xspace}
\newcommand{\ie}{{\em i.e.,}\xspace}

\ifCLASSOPTIONcompsoc
  \usepackage[nocompress]{cite}
\else
  \usepackage{cite}
\fi
\ifCLASSINFOpdf
\else
\fi
\begin{document}
%


\title{
    \Large \bf
    \texttt{MatterProbe}: Directed Greybox Fuzzing of
    Vendor-Specific Firmware Logic
}


\author{
    Igor Mogou$^{1,3}$ \quad
    Lucien Dikla Ngueleo$^{2}$ \quad
    Kevin Jiokeng$^{1}$ \quad
    Valéria Loscri$^{2}$\\[0.5em]
    $^{1}$École Polytechnique \qquad
    $^{2}$Inria Lille \qquad
    $^{3}$ENSPY, University of Yaoundé I
}

\maketitle



\maketitle

\begin{abstract}
Matter is an application-layer protocol designed to enable interoperability among heterogeneous IoT devices and vendors.
While the official Matter SDK is extensively tested, vendor-specific code that extends it with proprietary features and business logic represents an important security-testing surface that is not directly covered by standard SDK-level testing.
Testing such logic is challenging because embedded firmware statically combines application, SDK, and OS/RTOS code into a single binary, making vendor-specific functions difficult to isolate.
In addition, physical devices provide limited execution visibility, preventing the coverage feedback required for greybox fuzzing.
In this work, we present \textsc{\thesystem}, a framework for identifying and selectively fuzzing vendor-specific logic in Matter based firmware.
We formulate vendor-code identification as an Out-of-Distribution (OOD) detection problem, distinguishing known SDK/OS functions from previously unseen vendor-specific functions, which are then targeted by directed greybox fuzzing.
To provide execution feedback, we develop a firmware rehosting environment for ESP and nRF platforms that preserves Matter communication while exposing
basic-block coverage.
Our system successfully rehosts $36$ production firmware
images, and our OOD detector achieves up to 96.7\% AUROC, demonstrating the feasibility of automatically isolating vendor-specific code for targeted security testing.
\end{abstract}

\section{Introduction}
\label{sec:introduction}

Interoperability across Internet of Things (IoT) platforms and smart home ecosystems remains a persistent security and engineering challenge~\cite{anandayuvaraj2022iotfailures,rezaei2026sok}.
Typically, hardware vendors implement proprietary communication protocols, which prevents seamless interoperation among devices from different manufacturers.
To bridge this fragmentation, the Connectivity Standards Alliance (CSA), a consortium of major industry leaders, introduced Matter, an open-source unified application-layer standard.
Designed to run over heterogeneous transport stacks including IPv6, Wi-Fi, Thread, and Bluetooth Low Energy (BLE), Matter aims to simplify integration across smart home, healthcare, building automation, and industrial environments~\cite{matter_smarthome_devices}.

\begin{figure}[t]
  \centering
  \includegraphics[width=\linewidth]{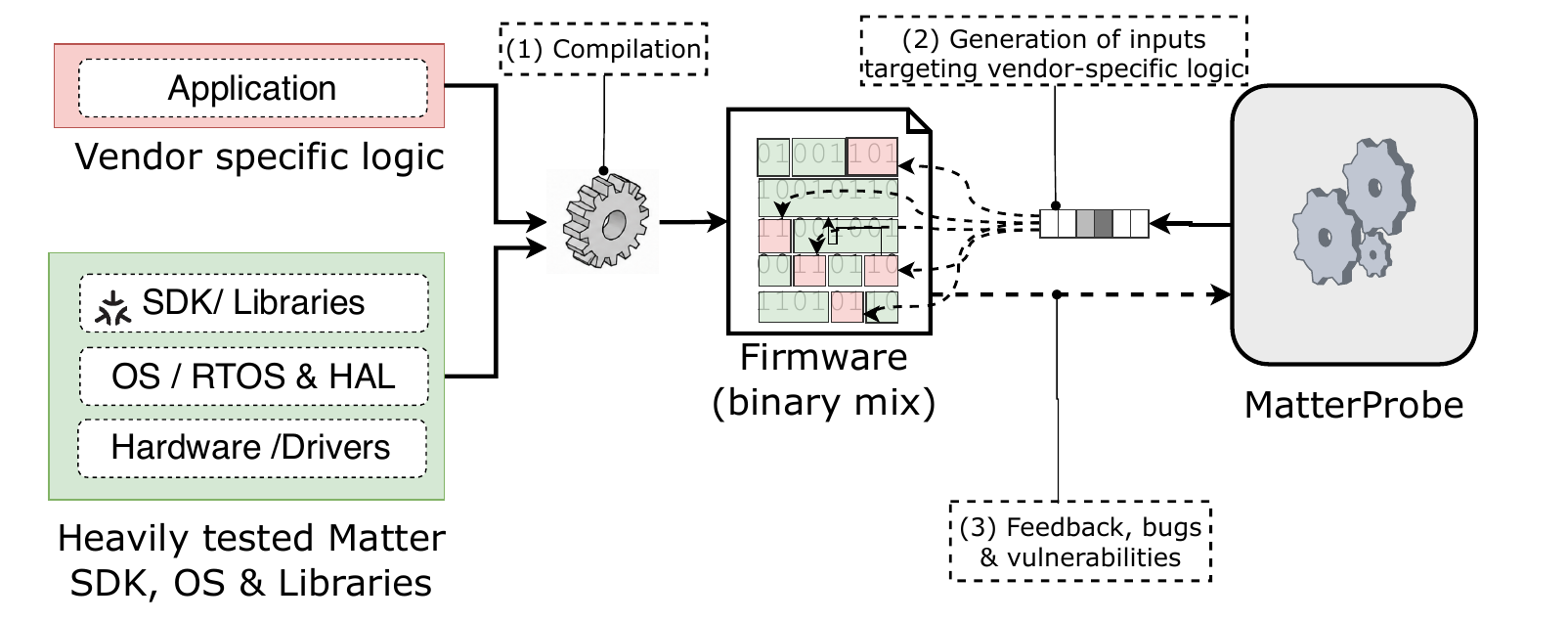}
  \caption{\algo targets insufficiently tested vendor-specific logic in binary mixed firmware to uncover bugs and vulnerabilities.}
  \label{fig:system-advertisement}
\end{figure}

To facilitate adoption, the CSA provides the reference Matter SDK, a core codebase that defines standardized data models and device behaviors called clusters (e.g., the \texttt{OnOff} or \texttt{LevelControl} clusters)~\cite{csa_matter_core_1_6_1_2026}.
Because it serves as the foundational root of trust for millions of devices, the reference Matter SDK undergoes rigorous security vetting, including continuous automated fuzzing via Google's \emph{OSS-Fuzz} alongside academic security evaluations leveraging \emph{American Fuzzy Lop} (AFL)~\cite{connectedhomeip}.

When commercial vendors adopt Matter, they rarely deploy the SDK as-is.
Instead, using design patterns such as the C++ Curiously Recurring Template Pattern (CRTP), developers extend the SDK to integrate low-level hardware abstraction layers (HALs) and implement product-specific functionalities, diagnostic interfaces, and custom manufacturer-specific clusters~\cite{ matter_smarthome_faq}.
Although chip vendors, such as Nordic Semiconductor and Espressif, maintain automated continuous integration (CI) testbeds to validate basic platform integrations, the final proprietary application layer introduced by device manufacturers is not directly covered by standard certification processes~\cite{csa_matter_core_1_6_1_2026}.
This vendor-specific code therefore represents a complementary and largely unexplored attack surface, potentially introducing non-standard memory corruption vulnerabilities, logic flaws, and insecure custom endpoints.

Existing security testing approaches suffer from a fundamental blind spot in scavenging. Indeed, state-of-the-art Matter security frameworks primarily focus on conformance testing and protocol compliance.
For example, tools such as mGPTFuzz \cite{ ma2024mgptfuzz} employ specification-derived state generation to perform black-box testing of physical, commercially available devices, while solutions like MatterGuard \cite{ma2025matterguard} assess specification compliance by generating and executing test cases against virtual Matter devices implemented using the reference Matter SDK. 
Although effective in discovering protocol-level flaws and standard SDK defects, these approaches treat firmware as a uniform, black-box target and fail to inspect or prioritize the logic added by the vendor.
UMCCI Checker~\cite{wang2025hidden} is arguably the closest related work to \algo.
Its main contribution is the identification of security flaws in how vendors expose Matter control and access-control capabilities through their applications and controllers.
To guide their analysis, the authors formulate three security requirements: visibility of access-control information, trustworthiness of the information presented to users, and the ability to effectively update and revoke access privileges.
The approach is certainly interesting and provides a systematic analysis of security issues in vendor-specific Matter integrations.
However, its scope is primarily focused on user-facing control interfaces and access-control management.
It does not provide a general-purpose analysis of proprietary vendor logic across the IoT software stack, particularly application-specific code introduced by device manufacturers.
Unlike SDK-level conformance checkers (MatterGuard), specification-driven black-box fuzzers (mGPTFuzz), and controller-side UI auditors (UMCCI Checker), MatterProbe directly isolates and fuzzes proprietary vendor logic inside stripped commercial firmware with internal coverage feedback and memory-safety oracles.
To systematically investigate this unexamined attack surface, this work addresses the following main research question (RQ):
{\bf \em To what extent do heterogeneous Matter vendor implementations preserve the security guarantees defined by the Matter specification, and how can systematic and automated testing identify implementation-specific vulnerabilities and cross-vendor security weaknesses?}
To answer this overarching question, we decompose our investigation into three concrete sub-questions:
\textbf{RQ1 (Vendor Extension Scope)}: To what extent does the addition of vendor-specific logic in production Matter firmware introduce security vulnerabilities that fall outside the functional scope of standard certification?
\textbf{RQ2 (Binary Structural Isolation)}: How can static binary analysis and out-of-distribution (OOD) machine learning disaggregate monolithic IoT firmware binaries to isolate proprietary vendor functions from the underlying SDK and RTOS components?
\textbf{RQ3 (Targeted Execution \& Rehosting)}: How can adaptive firmware rehosting enable coverage-guided, directed greybox fuzzing focused specifically on proprietary vendor logic without source code or native execution visibility?
\textbf{Challenges.}
Fuzzing this vendor-added software layer in commercial, production-grade Matter firmware presents three major technical hurdles:
\begin{itemize}[leftmargin=5mm]
    \item {\bf Challenge C1: Interleaving components in Monolithic Binaries (Binary Mix).}
    Unlike desktop or Linux-based IoT platforms that enforce dynamic linking (.so) and clear boundaries between user-space applications, shared libraries, and the operating system, microcontroller unit (MCU) firmware statically links application code, the Matter SDK, third-party libraries, and the Real-Time Operating System (RTOS) into a single monolithic binary.
    Because production binaries are stripped of symbols, distinguishing proprietary vendor functions from known SDK or system code is extremely difficult.
    \item {\bf Challenge C2: Invisibility for Execution in Commercial Devices.}
 Effective greybox fuzzing relies on fine-grained execution feedback (\eg basic-block code coverage) to guide input mutation.
    However, physical commercial Matter devices expose no internal runtime state, rendering direct coverage collection infeasible and forcing existing approaches into inefficient black-box testing.
    \item {\bf Challenge C3: Rehosting \& Target Prioritization Deficits.}
    Overcoming execution opacity via hardware rehosting is non-trivial, as no unified rehosting framework exists to emulate production-compiled Matter firmware across leading commercial chipsets (\eg Espressif ESP32 and Nordic nRF52/nRF53 series).
    Furthermore, even within an emulated environment, conventional greybox fuzzing explores the binary globally, wasting execution cycles on heavily fuzzed, standard SDK/RTOS routines rather than reaching the unvetted vendor logic.
\end{itemize}	
\textbf{Contributions.}
To overcome these challenges, we present \algo, a framework that shifts Matter security testing from global protocol exploration to directed coverage-guided fuzzing of proprietary vendor code, as shown on Figure~\ref{fig:system-advertisement}.
\algo operates directly on production binaries, disaggregating monolithic firmware, emulating hardware dependencies, and targeting unvetted vendor logic.
Specifically, this paper makes the following key contributions:\\
{\bf OOD-Based Vendor Code Identification Engine (C1)}: We design an Out-of-Distribution (OOD) machine learning model capable of auditing stripped monolithic production firmware.
By profiling known Matter SDK, platform driver, and RTOS instruction-level signatures, \algo automatically isolates custom, vendor-added functions as out-of-distribution code.\\
{\bf Unified Matter Firmware Rehosting Framework (C2)}: We develop a high-fidelity rehosting environment tailored for production Matter firmware across the two dominant MCU hardware platforms Espressif (ESP-IDF) and Nordic Semiconductor (nRF Connect SDK/Zephyr RTOS) which together power the vast majority of commercial Matter deployments.\\
{\bf Directed Greybox Fuzzing Engine (C3)}: We implement a targeted greybox fuzzing engine that integrates runtime basic-block coverage feedback from our rehosting layer.
By prioritizing execution paths that lead directly to isolated vendor functions, \algo systematically exercises product-specific logic while avoiding redundant exploration of standard SDK code.\\
{\bf Empirical Vulnerability Evaluation}: We evaluated \algo on a fleet of commercial production Matter firmware images, demonstrating its ability to identify previously undiscovered memory corruption bugs, specification compliance violations, and vendor-specific security weaknesses.
We evaluated \textsc{MatterProbe} across the Espressif and Nordic ecosystems, which together represent 71.83\% of unencrypted firmware images on the Matter Distributed Compliance Ledger (DCL). Our OOD detector isolates vendor-specific functions from known SDK and RTOS code with up to 0.967 AUROC (0.140 FPR@95\%). Using our extended Renode rehosting platform and synchronized controller--emulator snapshotting which reduces per-iteration reset latency by $16\times$--$39\times$ (down to 0.5 -- 1.3\,s) we fuzz 11 commercial Matter products across four SoCs over 28,160  worker-hours (21.45 million executions), uncovering 9 distinct memory-corruption vulnerabilities (3 use-after-free, 3 double-free, 2 heap buffer overflows, and 1 stack buffer overflow) within proprietary vendor logic or its interface with the Matter SDK. All identified vulnerabilities were responsibly disclosed to the respective device manufacturers prior to publication.

\section{Background and Motivations}
\label{sec:background}
In this section, we examine and analyze key aspects of the Matter standard that may introduce security vulnerabilities in IoT devices and ecosystems. 
\subsection{Matter Vendor Logic Addition}
\label{sec:vendor-logic-addition}
Matter aims to enable interoperability between IoT devices and in a larger way between IoT ecosystems (Apple Home, Google Home, Amazon Alexa, etc.). 
For this purpose, it provides a software stack composed of standard elements that IoT devices can use depending on their type, \eg \texttt{LevelControl} for lighting devices, \texttt{Door Lock} for security systems, or \texttt{OnOff} cluster for all devices. 
As these components cannot be exhaustive, Matter also allows manufacturers to introduce non-standard manufacturer-specific elements, including clusters, commands, events, attributes, and data fields~\cite{Matter24}.
These extensions enable manufacturers to implement product-specific features while remaining interoperable with the Matter ecosystem.
However, while Matter products undergo a structured certification process (development, self-testing, testing by an Authorized Test Laboratory, certification, and recertification through OTA updates), the specification clarifies that the functionality of manufacturer-specific elements is not tested as part of the certification process \cite{matterCertification}.
The certification process only checks that these added elements do not alter the standard behavior of Matter.
Therefore, production firmware may contain proprietary logic that lies outside the functional scope of standard certification, and that may suffer from classic embedded flaws such as buffer overflows, format string vulnerabilities, or integer overflows.
This motivates {\bf RQ1}.


\subsection{IoT Firmware Compilation}
\label{sec:monolithic-firmware-complilation}
Software running on IoT devices typically combines application code, third-party libraries, an operating system, and platform-specific components.
The resulting binary layout is largely determined by the target platform.
On more capable devices, these components run on top of a general-purpose operating system like Linux and are compiled into separate executables and shared libraries with \emph{clear} boundaries between them.
However, most IoT devices are built around resource-constrained microcontrollers~\cite{muench2018you, challenges-in-firmware-rehosting}.
On these platforms, all components are compiled and linked into a single \emph{monolithic} firmware image in which the code of every source is interleaved~\cite{gustafson2023shimware,huang2024taie}.
Matter devices usually fall into this category: their firmware bundles the application logic, the Matter stack, a real-time operating system (RTOS), and vendor-specific platform code.
For example, Matter devices built on Nordic chips rely on the nRF Connect SDK and the Zephyr RTOS~\cite{csa_nrfconnect_matter,connectedhomeip_nrfconnect}, while Espressif's ESP-Matter is built on top of ESP-IDF~\cite{espressif_espmatter}.
In both cases, the build system statically links all components into a single firmware image~\cite{zephyr_application_build,espressif_buildsystem}.

Beyond the way components are linked together, the compilation step itself introduces significant variability in the final firmware image.
Differences in toolchain, compiler version, optimization level, or target architecture can lead to substantially different instruction sequences and control-flow structures, even when derived from the same source code~\cite{marcelli2022binarysimilarity}.
Compiler optimizations, in particular, can inline, reorder, or relocate code while preserving the program's semantics~\cite{he2024hermessim}.
This dual challenge, component interleaving and binary-level variability, makes it extremely difficult to inspect, segment, and securely audit statically linked IoT firmware, and motivates {\bf RQ2}.


\subsection{Firmware Rehosting}
\label{sec:background-firmware-reshosting}
Firmware rehosting consists in executing a device's firmware in a software-controlled environment, such as an emulator, instead of on its original hardware.
This gives far more visibility and control than the physical device does~\cite{clements2020halucinator}: the analyst can inspect and modify the internal state at any point, instrument execution, and run many instances in parallel.
Rehosting therefore supports a wide range of tasks, from development, debugging, and timing analysis to security assessment and vulnerability discovery, and enables scalable IoT security analysis.

The main obstacle to rehosting is the tight coupling between firmware and the hardware it runs on.
Emulating the processor's instruction set is not enough: the rehosting environment must also reproduce the behavior of on-chip and off-chip peripherals, memory-mapped I/O (MMIO) regions, interrupts, and communication interfaces~\cite{clements2020halucinator,feng2020p2im,scharnowski2022fuzzware}.
Because peripherals vary widely between microcontroller families and vendors, this modeling effort is substantial and usually has to be repeated for each new device.
Existing approaches therefore make different trade-offs between rehosting effort and fidelity.
Some intercept calls to hardware abstraction layer functions and replace them with high-level handlers~\cite{clements2020halucinator}, while others automatically infer models of peripheral behavior from the firmware's MMIO accesses~\cite{feng2020p2im,scharnowski2022fuzzware}.
Because hardware peripherals vary drastically across chip families and vendors, manually building high-fidelity peripheral models requires immense engineering effort that must be repeated for every new device.
In practice, the required fidelity depends on the analysis goal: operations that are irrelevant to the task can be replaced with simple placeholder handlers, while those that affect the analyzed behavior call for more faithful models.
The significant potential of rehosting, contrasted with the aforementioned challenges, provides the motivation for {\bf RQ3}.


\section{\thesystem's Overview}
\label{sec:system-overview}

\begin{figure*}[t]
    \centering
    \includegraphics[width=.8\linewidth]{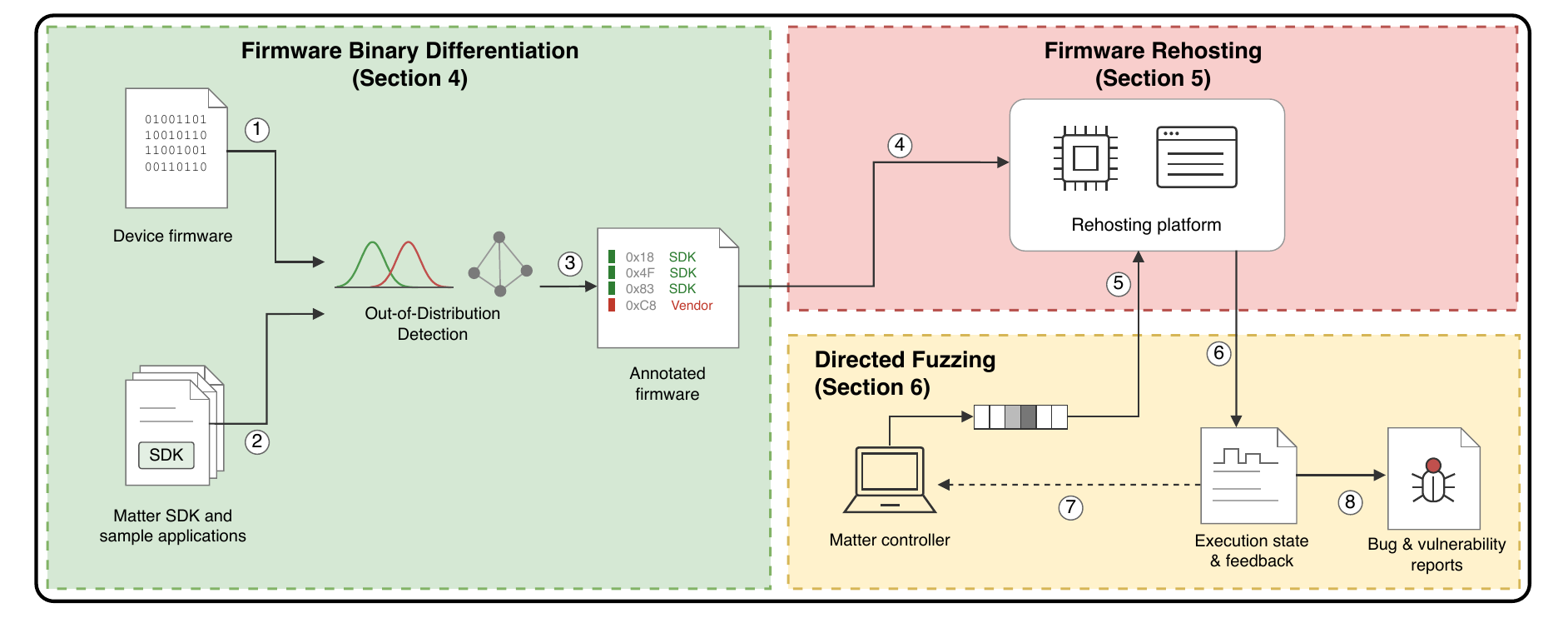}
    \caption{Overview of \algo's pipeline.
    The system takes a production firmware image as input (1) and compares it with reference SDKs and applications (2) using out-of-distribution detection, identifying regions likely to implement vendor-specific logic (3).
    The annotated firmware is then rehosted in an emulator (4).
    A state-aware directed greybox fuzzer generates inputs to exercise the vendor logic (5), guided by execution feedback collected from the emulator (6).
    Finally, \algo produces a report of bugs and vulnerabilities (8).
    }
    \label{graphics:system-overview}
\end{figure*}

\algo aims to uncover bugs and vulnerabilities in the vendor-specific logic that manufacturers add on top of the Matter SDK, which the certification process generally does not test.
Taking a device firmware image as input, \algo analyzes it with a three-stage pipeline designed to address the challenges outlined in Section~\ref{sec:introduction}.

Figure~\ref{graphics:system-overview} gives an overview of its architecture.
First, a \emph{binary code differentiation} step (Section~\ref{sec:binary-code-differentiation}) identifies the functions that belong to the vendor-specific logic and labels them as fuzzing targets.
Second, the firmware is \emph{rehosted} in a fully virtualized environment (Section~\ref{sec:firmware-rehosting}) that executes it with enough fidelity and speed for fuzzing.
Third, a \emph{state-aware directed greybox fuzzer} (Section~\ref{sec:directed-greybox-fuzzing}) generates inputs and steers execution toward the labeled vendor-specific basic blocks.
Finally, \algo reports the bugs and vulnerabilities found during fuzzing.

\section{Firmware Rehosting}
\label{sec:firmware-rehosting}

\subsection{Rehosting Goals}
\label{sec:rehosting-goals}
\algo prioritizes testing the logic that the vendor adds to a Matter firmware.
Given an input firmware, the previous stage of our pipeline (Section~\ref{sec:binary-code-differentiation}) annotates it to distinguish candidate vendor-specific functions from SDK/RTOS code.
These candidates are natural targets for a \textit{Directed Greybox Fuzzer} (DGF) (Section~\ref{sec:directed-greybox-fuzzing}): unlike conventional greybox fuzzing, which mainly seeks to maximize overall coverage, directed greybox fuzzing explicitly steers input generation and selection toward a set of target locations in the program~\cite{bohme2017directed}.
Fuzzing directly on a physical device offers little to no visibility into the internal state of the firmware.
This is because embedded systems provide limited introspection capabilities, and debugging interfaces are often absent or disabled on commercial devices~\cite{clements2020halucinator, feng2020p2im}.
In our setting, the fuzzer requires execution feedback to estimate how close each input gets to the targeted vendor-specific functions and to guide subsequent mutations.
Firmware rehosting meets this need by executing the firmware in a controlled software environment that offers more visibility and instrumentation than the original device~\cite{clements2020halucinator}.


\subsection{Rehosting Challenges}
\label{sec:rehosting-challenges}
Beyond the generic difficulty of faithfully reproducing the peripherals, MMIO regions, interrupts, and timers on which firmware execution depends~\cite{clements2020halucinator,feng2020p2im,scharnowski2022fuzzware}, rehosting Matter firmware raises additional constraints due to the diversity of its communication stacks and their tight integration with the hardware.
Operational communication can run over Thread or Wi-Fi/Ethernet, while Bluetooth Low Energy is used to establish initial connectivity during commissioning~\cite{csaMatter13,csaMatterOverview}.
A Matter firmware may therefore depend simultaneously on network stacks, radio drivers, cryptographic mechanisms, and operating system services, which increases the amount of hardware and software state that the rehosting environment must preserve. Timing and hardware events can further determine how deep the firmware can execute. Overall, our rehosting environment must preserve enough of the hardware and network behavior to execute the complete Matter protocol, including network communication, device discovery, secure sessions, and RTOS interrupts and timers, while allowing us to observe the execution of the firmware.

\subsection{Rehosting Platform}
\label{sec:rehosting-platform}

Within this trade-off, we favor fidelity: we execute as much of the original firmware code as possible and restrict hooks and stubs to the hardware interactions that cannot be reproduced directly.
Among existing rehosting platforms, \ie P2IM~\cite{feng2020p2im}, Fuzzware~\cite{scharnowski2022fuzzware}, HALucinator~\cite{clements2020halucinator}, and Renode~\cite{antmicrorenode}, we first selected HALucinator because it natively supports both architectures we target, ARM and RISC-V, and provides a set of reusable peripheral models, with its \textit{High-Level Emulation} (HLE) approach.
However, this implementation revealed performance limitations as well as insufficient handling of interrupts raised from peripheral stubs, despite a queue-based interrupt management mechanism we implemented.
The HALucinator authors, whom we contacted, confirmed that its interrupt mechanism was not suited to our needs.

We therefore selected Renode~\cite{antmicrorenode} as our main rehosting environment because of its suitable interrupt model.
Renode also natively supports the dual-core configurations required by some SoCs.
Since Renode does not natively support all targeted platforms, notably the ESP32-C6 and ESP32-H2, we forked the project and extended its hardware support.

\subsection{Rehosting Implementation}
\label{sec:rehosting-implementation}

\begin{table}[t]
    \centering  
    \footnotesize
    \caption{Rehosting Effort. Peripherals and components added/extended to Renode.
    }
    \label{tab:rehosting-effort}
   
    \setlength{\tabcolsep}{5pt}
    \renewcommand{\arraystretch}{1.25}
    \begin{tabularx}{\linewidth}{@{}X c r r r@{}}
    \toprule
    \textbf{Family} & \textbf{\shortstack{Peripherals\\Added/Ext.}} & \textbf{\shortstack{Virtual\\Bridges}} & \textbf{\shortstack{Other\\components}} &
    \textbf{\shortstack{Lines\\of code}} \\
    \midrule
    ESP32-C6 & 19/0 & 2 & 1 & 4\,485 \\
    ESP32-H2 & 2/0 & 2 & 0 & 1\,436 \\
    nRF52840 & 4/6 & 2 & 1 & 4\,487 \\
    nRF5340  & 5/0 & 1 & 0 & 1\,234 \\
    \midrule
    \textbf{Total} & \textbf{30/6} & \textbf{7} & \textbf{2} & \textbf{11\,642} \\
    \bottomrule
    \end{tabularx}
\end{table}

\subsubsection{Full-virtualized Rehosting}
Handling communication capabilities is the most challenging part of Matter firmware rehosting.
To address this challenge, we explored two different approaches: (i) a physical peripherals based approach and (ii) a fully-virtualized one.
In approach (i), the system relies on bridges that connect the radio peripherals modeled in Renode to real interfaces.
On transmission or reception, the bridge retrieved the buffer address exposed by the peripheral, for instance through the \texttt{PACKET\_PTR} register, and then reads or writes the frame directly at the address expected by the firmware.
This approach showed high latency due to the processing at the real peripheral, therefore limiting the number of fuzzing test cases that could be generated by time unit.

In approach (ii), we implement fully-virtualized peripherals to speedup processing.
To this end, we first identify the transmission mechanism employed by the peripherals, \eg setting a specific bit in the memory to $1$ or $0$ depending on the Tx/Rx state.
Second, we implement a virtual bridge whose role is to extract (in case of \texttt{Tx}) or inject (\texttt{Rx}) the packet to be transmitted/received.
Because of different observed behaviors, there exist one such virtual bridge per SoC and required communication stack.
Overall, the functioning of virtual bridges consists in hooking the \texttt{Tx} and \texttt{Rx} functions, and reading/writing from the buffer to the virtual device, and vice versa.
This custom tailored mechanism allows successful communication with a controller running on the same computer.

\subsubsection{Handling Specificities from SoCs, SDKs and RTOS}
Successful rehosting has to take into account many Specificities  including SoC-, SDK- and RTOS-specific behaviors.
We adjusted several timing parameters, notably the acknowledgment delays for fragmented packets and several timers related to OpenThread and frame reception, to compensate for the speed difference between emulated execution and physical interfaces.
The bridges also decouple physical events from their processing by the firmware through FIFO queues implemented with ZeroMQ: they place received packets in a reception queue and outgoing packets in a dedicated transmission queue before sending them.
Also, some RTOS- and SDK-specific behaviors have to be taken into account.
For example the functions \texttt{mpsl\_lib\_init\_internal}\footnote{\url{https://github.com/nrfconnect/sdk-nrf/blob/674841c77baa53b85f1e6c63546d80ead0d7407f/subsys/mpsl/init/mpsl_init.c\#L436}} and \texttt{rtc\_clk\_cpu\_freq\_to\_pll\_mhz} \footnote{\url{https://github.com/espressif/esp-idf/blob/0e6b480f858c69862ffb6001d96e9eef74599a6e/components/esp_hw_support/port/esp32h2/rtc_clk.c\#L221}} look up parameters that are expected to be hard-coded in hardware registers.
Failing to handle this function inevitably leads to crashes at boot.
We handle these behaviors with specific hooks, for successful rehosting.

\subsubsection{Rehosting Effort}
\label{sec:rehosting-effort}
Our implementation comprises 30 new and 6 extended peripheral models written in C and C\#: 21 new models for ESP platforms, and 9 new and 6 extended models for NRF platforms. It also includes the resource files, hooks, and stubs required to execute the firmware.
Table~\ref{tab:rehosting-effort} shows the number of components written or extended for each SoC, and the corresponding number of Lines of Code.
These extensions include random number generation, part of the radio behavior, the PPI peripheral on NRF, and the interrupt matrix on the ESP32-C6.
Upon acceptance, we will make this rehosting system open-source to the community.
We believe that such a system can be helpful for future work, including on firmware vulnerability assessment or large-scale automation.

\subsubsection{Basic blocks instrumentation}
Finally, we instrument Renode at the basic-block level to record the coverage achieved by each fuzzing input.
We export this information to the fuzzer as the greybox feedback used to select relevant inputs and steer fuzzing campaigns toward the target functions identified in the previous stage.

\section{State-Aware Directed Greybox Fuzzing}
\label{sec:directed-greybox-fuzzing}

\subsection{Fuzzing Goals and Challenges}
\label{sec:fuzzing-goals-and-challenges}


Unlike conventional greybox fuzzing, which aims to maximize overall coverage of the firmware, directed greybox fuzzing uses execution feedback to prioritize predefined program locations.
In our setting, the vendor-specific functions identified in the first stage (Section~\ref{sec:binary-code-differentiation}) serve as fuzzing targets, which focuses the testing effort on code that standard Matter certification covers insufficiently.
We build our fuzzer on AFLGo~\cite{bohme2017directed}, the directed version of AFL~\cite{afl} which is most widely used fuzzer in the literature.

Fuzzing such complex firmware presents three main challenges. First, Matter is highly stateful; device states, secure sessions, and Interaction Model (IM) transactions evolve during execution~\cite{matter_spec, ma2025matterguard}.
Chaining test cases without accounting for this state undermines determinism, yet recommissioning the device for every iteration is prohibitively expensive.
Second, Matter communications are cryptographically protected via CASE sessions.
Any modification that fails to recompute authentication data invalidates the Message Integrity Code (MIC), causing the device to reject the message before it reaches the application logic~\cite{matter_spec}.
Consequently, plaintext network fuzzers are inapplicable.
Third, messages must adhere to the protocol's TLV format~\cite{ma2025matterguard,matter_spec}.
This structural constraint hinders byte-level fuzzers like AFL, as the device rejects most mutated messages before they reach deep application-level processing~\cite{ma2025matterguard}.

\algo addresses these challenges with three complementary mechanisms: (i)~synchronized snapshotting (Section~\ref{sec:stateful-fuzzing}), (ii)~pre-encryption recording and injection (Section~\ref{sec:pre-encyption-recording-and-injection}), and (iii)~TLV-aware mutation (Section~\ref{sec:tlv-aware-mutation}).
During execution, dedicated \emph{oracles} analyze memory and execution traces to detect potential bugs and vulnerabilities (Section~\ref{sec:execution-feedback-and-oracles}), and we design the fuzzing infrastructure to scale (Section~\ref{sec:fuzzing-scalability}).


\subsection{Stateful Fuzzing through Synchronized Snapshotting}
\label{sec:stateful-fuzzing}

To enable deterministic, state-aware fuzzing of Matter devices, a fuzzer should be able to restore the target to a known and reproducible post-commissioning state between independent test cases. Such restoration is essential to prevent residual protocol and application state from affecting subsequent executions, and to ensure reliable bug reproduction. Existing Matter testing approaches do not explicitly address this requirement. MatterGuard~\cite{ma2025matterguard} relies on YAML-based conformance tests executed through a Matter controller, but does not provide a dedicated hardware-state rollback mechanism. Similarly, mGPTFuzz~\cite{ma2024mgptfuzz} performs specification-guided, FSM-based fuzzing of physical Matter devices, but does not describe a mechanism for restoring devices to a known state after each test case. Consequently, crashes or persistent state corruption can complicate test isolation and recovery, potentially requiring device-specific recovery procedures and, in some cases, re-commissioning.
While relying on live session continuation or full re-commissioning is acceptable for small suites of structured conformance tests, it quickly becomes prohibitively slow for coverage-guided greybox fuzzing, which executes millions of mutated inputs.

To address this challenge, we introduce a synchronized snapshotting mechanism: we capture the system state immediately after commissioning and CASE session establishment, when the device is ready to receive commands, and restore it before each test case. Enabled by full-system rehosting, the snapshot captures the complete CPU and memory state of the emulator. However, restoring the firmware alone would cause the cryptographic message counters of the controller and the device to diverge, triggering anti-replay rejections. We therefore restore the emulator snapshot simultaneously with the corresponding cryptographic session state of the \texttt{chip-tool} controller. This synchronized restoration avoids renegotiating a CASE session for each input while keeping the encrypted session consistent.

\subsection{Pre-Encryption Recording and Injection}
\label{sec:pre-encyption-recording-and-injection}
To produce valid encrypted messages, we mutate messages before encryption.
Rather than recording frames on the network, we instrument \texttt{chip-tool}~\cite{chip_tool_guide} with a hook placed between the serialization of a message by the Interaction Model and its AES-CCM encryption.
In \texttt{RECORD} mode, this hook records the plaintext TLV payload; in \texttt{INJECT} mode, it replaces this payload with the one generated by the fuzzer.
The regular \texttt{chip-tool} pipeline then resumes, computing the MIC and encrypting the mutated message before transmission.

We build the initial seeds of the fuzzing campaign by running a corpus of predefined commands through \texttt{chip-tool} in \texttt{RECORD} mode.
We reuse the command corpus of mGPTFuzz~\cite{ma2024mgptfuzz}, which is derived from the Matter specification and covers various interactions, including command invocations, attribute reads, and attribute writes.

\subsection{TLV-Aware Mutation}
\label{sec:tlv-aware-mutation}
A purely byte-level mutation that ignores the message structure would quickly break the TLV encoding.
We therefore use structure-aware mutations that preserve the syntactic envelope of each message while modifying the values likely to influence the application logic.
We parse each TLV message into an abstract syntax tree (AST) and apply mutations primarily to the primitive values at its leaves, such as booleans, integers, or strings, while keeping the structural elements required for parsing consistent.
This strategy increases the likelihood that mutated inputs pass through the generic parsing layers and reach the firmware-specific application logic.
We implement this logic as a custom TLV mutator that replaces the default \emph{havoc} mutations of AFL.

\subsection{Execution Feedback and Oracles} 
\label{sec:execution-feedback-and-oracles}
  
To guide the fuzzer and detect vulnerabilities in closed-source binaries, our execution environment collects edge coverage, calculates a control-flow target distance metric, and monitors execution
through three emulator-level bug oracles.

\noindent \textbf{Coverage and Directed Distance Feedback.}
Execution coverage is collected via emulator hooks triggered at each basic-block entry and recorded into a standard AFL edge bitmap.  
For directed fuzzing, we adapt AFLGo~\cite{bohme2017directed} to binary firmware.
We statically recover the binary's inter-procedural Call Graph (CG) and intra-procedural Control-Flow Graphs (CFGs)
using Ghidra, precomputing the shortest-path distance from every basic block to the isolated target functions. 
During execution, the emulator accumulates the distances of visited basic blocks along the trace and reports the mean distance to AFLGo's power scheduler via shared memory, prioritizing seeds that execute closer to target handlers.

\noindent \textbf{Bug Detection Oracles.}
Bug detection relies on three complementary oracles implemented within the emulator:
\begin{itemize}
    \item \textbf{Crash Oracle (CPU Faults \& RTOS Panics):} Intercepts hardware CPU exception vectors (\eg, Cortex-M \texttt{HardFault}, \texttt{MemManage}) and kernel panic routines. The oracle unwinds the architectural exception stack frame to recover the true
    faulting program counter (\texttt{PC}) and register state (\texttt{LR}, \texttt{r0}--\texttt{r3}), isolating the root cause instead of attributing the crash to the panic handler.

    \item \textbf{Memory Oracle (Spatial \& Temporal Safety):} Implements an emulator-level shadow memory~\cite{serebryany2012addresssanitizer} tracking dynamic heap allocations by hooking      
    allocator routines (\texttt{malloc}, \texttt{free}). It bounds active allocations with poisoned redzones to catch \emph{spatial} errors (heap buffer overflows, out-of-bounds reads/writes), and
    tracks chunk lifecycle states to detect \emph{temporal} safety violations (use-after-free, double-free) at the exact instruction performing the invalid access. 

    \item \textbf{Stack Protector Oracle (Backward CFI):} Enforces backward-edge control-flow integrity~\cite{abadi2005control,burow2019sok} using an isolated shadow call stack. It records return
    addresses upon subroutine calls (\texttt{BL}, \texttt{BLX}) and verifies them upon return instructions (\texttt{POP \{PC\}}, \texttt{BX LR}), trapping stack buffer overflows and return-address
    overwriting before execution jumps to corrupted targets. 
\end{itemize} 

\noindent \textbf{Calibration Phase.}
During AFL's initial seed calibration phase, oracle alerts are logged for triage but prevented from emitting \texttt{SIGABRT} crashes. This avoids discarding valid seed inputs during harness
initialization, arming crash reporting once the main mutation loop begins.

\subsection{Scalability Considerations}
\label{sec:fuzzing-scalability}

The architecture of \algo is designed to scale horizontally by executing multiple independent instances of the target firmware in parallel. Each instance maintains its own isolated network environment and protocol state within a dedicated Linux network namespace (\texttt{netns}), equipped with an isolated mDNS proxy and a virtual Bluetooth HCI interface (\texttt{vhci}) provided by Bumble. Consequently, $N$ instances can be commissioned and executed concurrently without hardware or network contention, contributing independently to the directed fuzzing campaign via AFLGo's synchronized corpus queue. Integration with AFLGo relies on a persistent Python \textit{forkserver}. On each fuzzing iteration, the forkserver orchestrates synchronized state restoration, test-case injection, firmware execution, and feedback collection. When an emulator oracle detects an anomaly, the forkserver reports it to AFLGo as a \texttt{STATUS\_ABORT} signal (equivalent to \texttt{SIGABRT}). Rehosting also introduces an operational discovery challenge: \texttt{chip-tool} relies on mDNS to resolve the device's IP address prior to establishing a CASE session. Because the rehosted firmware advertises its presence without properly answering certain multicast queries over the virtual interface, we deploy \texttt{dnsmasq} alongside a custom mDNS proxy to respond to device hostname queries with its IPv6 link-local address, enabling the CASE handshake to complete reliably.

\section{Evaluation}
\label{sec:evaluation}

This section evaluates \algo and its individual components.
Specifically, we aim to answer the research questions \textbf{RQ1} (vendor extension scope), \textbf{RQ2} (binary structural isolation), and \textbf{RQ3} (targeted execution \& rehosting) introduced in Section~\ref{sec:introduction}.
We first assess \algo's ability to identify vendor-specific logic in Matter firmwares (Section~\ref{sec:vendor-logic-eval}), followed by its efficiency in rehosting commercially available products (Section~\ref{sec:Rehosting_results}).
Finally, we deploy the full \algo pipeline on these commercial firmwares to uncover vulnerabilities (Section~\ref{sec:fuzzing-results}).

\subsection{Vendor-Specific Logic Identification (RQ2)}
\label{sec:vendor-logic-eval}

\subsubsection{Evaluation Dataset}
\label{sec:vendor-logic-eval-dataset}
To evaluate the precision of vendor-specific logic identification, we require a ground-truth dataset where functions are labeled as either In-Distribution (ID, reference) or Out-of-Domain (OOD, vendor-specific logic).
We constructed this dataset by compiling applications using the pipeline described in Sections~\ref{sec:function_representation} and~\ref{sec:provenance_labeling}.
Unlike the training set, which consists exclusively of Matter applications, the evaluation set includes both Matter (ID) and non-Matter applications (OOD) to ensure a diverse distribution of OOD samples.
To maintain architectural consistency with the GNN training, we restricted the dataset to the ESP and nRF platforms.
We sourced additional Matter applications from the ESP-IDF and nRF Connect SDKs that were not used during training, supplementing them with non-Matter examples (\eg Zigbee, Bluetooth, TensorFlow, and Cloud applications) from the same SDKs.
The resulting dataset comprises $13$ applications: $8$ for ESP and $5$ for nRF; among these, $2$ is Matter and $11$ are non-Matter.
Detailed application metadata is provided in Table~\ref{tab:evaluation-dataset-apps} (Appendix~\ref{sec:evaluation-dataset-apps}).

To account for compiler variability, applications were compiled with multiple optimization levels.
To prevent data leakage between ID and OOD distributions, we utilized provenance information from \texttt{.map} files; a function is labeled OOD only if its originating library does not appear in any firmware within the training set.
The evaluation set was split into validation (20\%) and test (80\%) sets using stratified sampling to preserve ID/OOD proportions.
The validation set was used for monitoring convergence and implementing early stopping. Table~\ref{tab:dataset_summary} summarizes the datasets composition.

\begin{table}[t]
\centering
\caption{Dataset statistics.
The training set is entirely In-Distribution (ID).
The evaluation set is split into Test/Val partitions (80\%/20\%).
ID/OOD columns show class counts, with the number of function instances in parentheses.
\emph{ESP\&NRF lines are unions of ESP and NRF lines, not sums.}
}
\label{tab:dataset_summary}
\renewcommand{\arraystretch}{1.15}
\resizebox{\linewidth}{!}{%
\begin{tabular}{llrrrrr}
\toprule
\textbf{Dataset} & \textbf{Subset} & \textbf{elfs} & \textbf{Functions} & \textbf{Classes} & \textbf{ID} & \textbf{OOD} \\
\midrule
\multirow{4}{*}{\textbf{NRF}}
& Train                       & 48 & 235,032 & 8,373 & 8,373          & 0             \\
& Eval (total)                & 36 & 48,312  & 5,469 & 4,260 (39,759) & 1,209 (8,553) \\
& \quad$\hookrightarrow$ Val  & -- & 10,563  & 1,197 & 852 (8,151)   & 345 (2,412)    \\
& \quad$\hookrightarrow$ Test & -- & 37,749  & 4,272 & 3,408 (31,608) & 864 (6,141)    \\
\midrule
\multirow{4}{*}{\textbf{ESP}}
& Train                       & 42  & 160,914 & 6,982 & 6,982           & 0              \\
& Eval (total)                & 36 & 37,361 & 4,245 & 2,971 (33,311) & 1,274 (4,050)  \\
& \quad$\hookrightarrow$ Val  & --  & 7,718  & 957  & 594 (6,541)   & 363 (1,177)    \\
& \quad$\hookrightarrow$ Test & --  & 29,643 & 3,288 & 2,377 (26,770) & 911 (2,873)  \\
\midrule
\multirow{4}{*}{\textbf{ESP\&NRF}}
& Train                     & 90 & 395,948 & 14,344 & 14,344            & 0               \\
& Eval (total)              & 72 & 85,513 & 9,226 & 6,874 (73,516)  & 2,352 (11,997)  \\
& \quad$\hookrightarrow$ Val  & --  & 18,094  & 2,046  & 1,374 (14,727)    & 672 (3,367)     \\
& \quad$\hookrightarrow$ Test & --  & 67,419 & 7,180 & 5,500 (58,789)  & 1,680 (8,630)   \\
\bottomrule
\end{tabular}%
}
\end{table}

\subsubsection{Metrics}
\label{sec:evaluation_metrics}
OOD detection is evaluated using the Area Under the Receiver Operating Characteristic (AUROC) and the False Positive Rate (FPR) at fixed True Positive Rates (TPR), specifically FPR@80\% and FPR@95\%.
An example is considered \textit{positive} if it is classified as OOD.
In our context, maximizing the TPR is critical, as the primary goal is to identify as many OOD functions as possible to ensure comprehensive coverage of vendor-specific logic.

\subsubsection{OOD Detection Results} \label{sec:ood_results}


\begin{figure}[t]
    \centering
    \includegraphics[width=.8\linewidth]{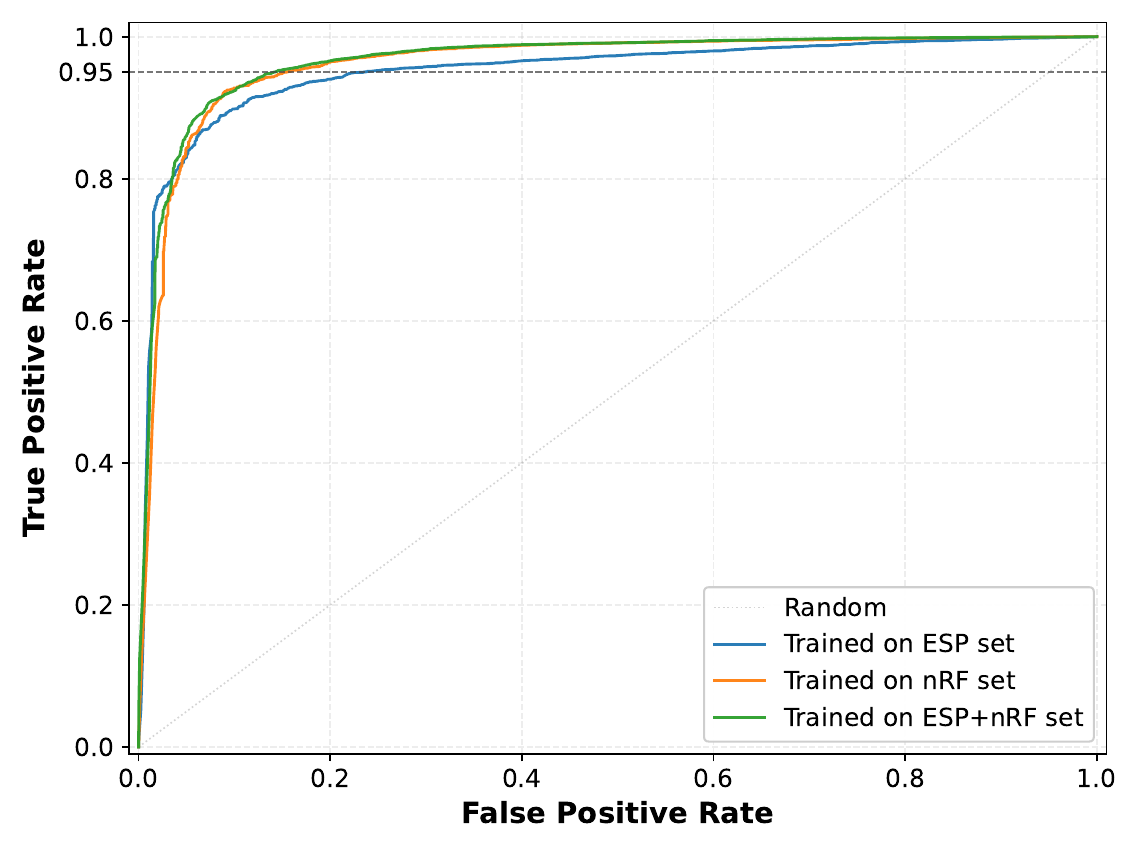}
    \caption{
    Receiver Operating Characteristic curve of \algo's vendor logic identification.
    \kevin{Normalement il faudrait update l'aspect ratio, agrandir tout ce qui est textuel (légende, labels des axes et graduation) et distinguer les courbes (pointillés, solide, etc.). Et dans la légende, mettre "trained on ESP set", "trained on...". Ce serait aussi bien d'avoir une ligne horizontale à TPR=0.95.}
    }
    \label{fig:roc-curve}
\end{figure}

Figure~\ref{fig:roc-curve} presents the Receiver Operating Characteristic (ROC) curves for \algo\ in the context of vendor-specific logic identification.
The results demonstrate that all versions of \algo\ effectively distinguish OOD functions from ID functions, achieving AUROCs of $0.961$, $0.954$, and $0.967$ for the NRF, ESP, and ESP\&NRF models, respectively.
This suggests that the performance of \algo\ is independent of the platform provenance of the training data.
Regarding the False Positive Rate, the ESP-trained model achieved the lowest FPR@80\% ($0.027$), compared to $0.038$ for NRF and $0.035$ for ESP\&NRF.
The lowest FPR@95\% was achieved by the ESP\&NRF model ($0.140$), while the ESP and NRF models reached $0.219$ and $0.156$, respectively.
Overall, the joint ESP\&NRF model yielded the superior performance, particularly in terms of AUROC ($0.967$) and FPR@95\% ($0.140$).
This indicates that joint training across multiple platforms enriches the representation of known code without compromising the separation between ID and OOD distributions. 
Based on these results, we utilize the ESP\&NRF model for subsequent evaluations.
We set the detection threshold $\sigma$ to achieve a TPR of $95\%$, which corresponds to $\sigma_{opt}=0.4487$ based on the ESP\&NRF validation set.

\subsection{Rehosting Results (RQ3)}
\label{sec:Rehosting_results}

\begin{table*}[t]
\centering
\caption{Rehosting validation across 11 commercial Matter products. Boot, commissioning, and application command exchange were successfully validated for every selected product. \kevin{Il faudrait rajouter les vendors, types et un identifiant unique qui permet de retrouver exactement l'application (url par exemple)}}
\label{tab:rehosting-validation}
\begin{tabular}{llllrrr}
\toprule
\textbf{Product}         & \textbf{SoC} & \textbf{RTOS} & \textbf{Transport} & \textbf{Boot (s)} & \textbf{Commissioning (s)} & \textbf{Restore (s)} \\
\midrule
Brighter Lamp            & ESP32-C6     & FreeRTOS      & BLE + Wi-Fi        & 10.5              & 8.4                & 1.1                  \\
LetianPai L730           & ESP32-C6     & FreeRTOS      & BLE + Wi-Fi        & 8.9               & 9.7                & 0.5                  \\
WAGO Home Relay 16 A     & ESP32-C6     & FreeRTOS      & BLE + Wi-Fi        & 13.4              & 6.4                & 1.2                  \\
\midrule
Onvis Smart Plug S4      & ESP32-H2     & FreeRTOS      & BLE + Thread       & 7.6               & 8.6                & 0.5                  \\
\midrule
Kwikset Halo Select Plus & nRF5340      & Zephyr        & BLE + Thread       & 15.2              & 9.7                & 1.3                  \\
Zimi Matter Connect      & nRF5340      & Zephyr        & BLE + Thread       & 14.6              & 8.8                & 0.9                  \\
Skylux Screen            & nRF5340      & Zephyr        & BLE + Thread       & 11.29             & 9.6                & 0.7                  \\
\midrule
Tridonic MTR-512         & nRF52840     & Zephyr        & BLE + Thread       & 10.6              & 7.8                & 0.5                  \\
Tridonic LED Converter   & nRF52840     & Zephyr        & BLE + Thread       & 17.4              & 15.2               & 1                    \\
Tridonic MTR-256         & nRF52840     & Zephyr        & BLE + Thread       & 19.6              & 14.7               & 1                    \\
Yale Smart Lock          & nRF52840     & Zephyr        & BLE + Thread       & 10.0              & 9.6                & 0.5                  \\
\midrule
\multicolumn{4}{r}{\bf Median}                                                   & \textbf{11.3}              & \textbf{9.6}                & \textbf{0.9}                  \\
\bottomrule
\end{tabular}%
\end{table*}

Our rehosting system based on Renode enabled the successful rehosting of both SDK example firmwares (ESP-IDF and nRF Connect) and eleven production firmwares from the Matter DCL.
The production set was curated from 66 candidate images targeting the supported ESP and NRF SoCs to maximize diversity across nine vendors, six application types, various transport protocols, and multiple RTOSs.
The successful execution of these images---covering booting, commissioning, and command processing---validates \algo's ability to operate production firmwares in a controlled environment.

The performance benefits of the snapshotting mechanism (Section~\ref{sec:stateful-fuzzing}) are detailed in Table~\ref{tab:rehosting-validation}.
All 11 products were validated through successful booting, operational certificate issuance, and CASE session establishment.
The combined boot and commissioning process took between $16$ and $34\text{s}$ per device (median boot: $11.3\text{s}$; median commissioning: $9.6\text{s}$).
By replacing this sequence with post-commissioning snapshot restoration, which takes only $0.5$ to $1.3\text{s}$, we achieved a significant speedup ranging from $16\times$ to $39\times$ across all tested products.
Overall, these results underscore \algo's ability to combine high-fidelity firmware rehosting with a high-throughput fuzzing architecture, drastically increasing the temporal efficiency of the testing process.

\subsection{Fuzzing Results (RQ1)}
\label{sec:fuzzing-results}

\begin{table*}[t]
\centering
\caption{Vulnerabilities identified during fuzzing on $11$ commercial firmwares.
\emph{Count}: number of distinct defects;
\emph{Nb triggering inputs}: number of inputs that trigger the behavior.
}
\label{tab:fuzz-vulnerabilities}
\begin{tabular}{llrrll}
\toprule
\textbf{Vulnerability Type} & \textbf{CWE} & \textbf{Count} & \textbf{Nb. Triggering Inputs} & \textbf{Potential Impact} & \textbf{Severity} \\
\midrule
Stack Buffer Overflow & CWE-121 & 1 & 9\,736 & RCE / Control Flow & Critical \\
Use After Free & CWE-416 & \textbf{3} & 76 & RCE / Info Leak & High/Critical \\
Heap Buffer Overflow & CWE-122 & 2 & 84 & RCE / Memory Corruption & High/Critical \\
Double Free & CWE-415 & \textbf{3} & 3 & RCE / Heap Corruption & High \\
\midrule
\textbf{Total} & & \textbf{9} & \textbf{9\,899} & -- & -- \\ \bottomrule
\end{tabular}
\end{table*}

\subsubsection{Fuzzing Setup}
\label{sec:eval-fuzzing-setup}
Our fuzzing evaluation focuses on the 11 commercial firmwares we rehosted within our environment.
We conducted the experiments on an NVIDIA Grace server equipped with 72 AArch64 cores and $480~\text{GiB}$ of RAM.
To maximize coverage, we executed multiple independent instances of the same firmware in parallel.
We used AFLGo~\cite{bohme2017directed} to orchestrate the fuzzing process, coordinating the generation and distribution of inputs across these instances.
To ensure a consistent starting point for subsequent executions, we restored each firmware instance to its post-commissioning state after every input execution.
We ran each campaign, corresponding to a specific firmware, using 64 workers with a time budget of $40\text{h}$, totaling $2,560\text{ worker-h}$.
The total number of executions per campaign ranged from $1.12$ to $2.75$ million (mean: $1.95$ million), with throughputs between $0.10$ and $0.27\text{ execs/s/worker}$ (mean: $0.17$).
Through these campaigns, we achieved firmware bitmap coverage ranging from $79.23\%$ to $96.10\%$ (mean: $87.60\%$).
These percentages represent the occupancy of a hashed edge-coverage bitmap rather than the fraction of firmware instructions, functions, or basic blocks covered, as multiple distinct transitions may map to the same bitmap entry.

\subsubsection{Rigorous Bug Verification}
\label{sec:bug-verification}
To detect vulnerabilities, \algo\ employs a set of oracles (Section~\ref{sec:execution-feedback-and-oracles}) that monitor execution feedback and memory states.
When an anomaly is detected, \algo captures and preserves the triggering input and reports it alongside detailed telemetry, including the fault address, the target function, and the corresponding call stack (call site and caller address).
To eliminate false positives, we adopt a rigorous verification workflow: we first rerun the preserved inputs and analyze the stack traces to ensure the reproducibility and uniqueness of each bug.
We then perform a manual audit of the disassembled machine code before confirming the identified behavior as a vulnerability.
This comprehensive reporting mechanism provides the necessary transparency to enable vendors to efficiently analyze and patch the discovered flaws.

\subsubsection{Identified vulnerabilities}
\label{sec:eval-identified-vulnerabilities}
The distribution of discovered vulnerabilities is detailed in Table~\ref{tab:fuzz-vulnerabilities}.
To ensure accuracy, we grouped multiple crash signatures and triggering inputs to identify 9 unique defects located either in the vendor-specific implementation or at the Matter SDK interface.
Every identified vulnerability is a memory or stack violation—namely \emph{use-after-free}, \emph{double-free}, \emph{heap-buffer-overflow}, and \emph{stack-buffer-overflow}.
These categories correspond to critical weaknesses (\texttt{CWE-416}, \texttt{CWE-122}, \texttt{CWE-415}, and \texttt{CWE-121}) that potentially enable \emph{Remote Code Execution} (RCE), \emph{Information Leakage}, or \emph{Denial of Service} (DoS).
In accordance with coordinated disclosure practices, we have reported these findings to the affected vendors.
We withhold the mapping between vulnerabilities and specific products until the corresponding patches are released to prevent exploitation.

\section{Discussion and Limitations}
\label{sec:discussion}
Our experimental evaluation demonstrates that combining OOD-guided binary differentiation with full-system rehosting enables effective, targeted greybox fuzzing of proprietary vendor logic in commercial Matter firmware. 
Below, we discuss current limitations. \\
\textbf{Scope of Rehosting and Engineering Effort}: \textsc{MatterProbe} eliminates the need for physical hardware during fuzzing operations of the two dominant Matter SoC ecosystems, namely Espressif and Nordic (that represent 71.83\% of Matter certified products). However, extending rehosting support to new chip families or device variants still demands non-trivial engineering effort. In particular, 7 of the 11 commercial products that have been evaluated in this work, required product-specific porting scripts, to stub board-level hardware dependencies such as proprietary bootloader checks. Automating peripheral and board-level stub synthesis is certainly a promising direction to scale rehosting.\\
\textbf{OOD Generalization Under SDK Version Drift}: Our OOD detector distinguishes vendor-added functions from known SDK/RTOS components with up to 0.967 AUROC by training on multi-optimization builds of reference SDK examples. However, commercial firmware in the wild is compiled against diverse historical releases of ESP-IDF, Zephyr, and the Matter SDK. Major refactoring or function inlining across SDK versions can shift function embeddings away from the reference distribution, increasing false positives in target selection. Incorporating multi-version SDK snapshots into the In-Distribution reference set can mitigate version drift while keeping the target set compact.

\section{Ethics Considerations}
\label{sec:ethics-considerations}
We have followed a responsible disclosure process for the nine memory-corruption vulnerabilities identified during the evaluation of \algo.
All affected vendors were notified of the findings upon completion of our analysis.
As these notifications were initiated recently, the remediation process is currently in progress.
To mitigate the risk of misuse and prevent immediate reproduction of these vulnerabilities by third parties, we intentionally omitted specific exploit primitives and sensitive implementation details from this paper.
All experiments were conducted on hardware owned by the researchers within a controlled, isolated laboratory environment; no live production systems or third-party users were targeted or affected during the course of this research.

\section{Related Work}
\label{sec:rw}

\textsc{MatterProbe} sits at the intersection of Matter security testing, binary code similarity analysis, embedded firmware rehosting, and directed greybox fuzzing.

\paragraph{\textbf{Matter Ecosystem Security and Fuzzing}} Recent research has examined Matter security across protocol, SDK, and controller layers. At the device and protocol level, \textsc{mGPTFuzz}~\cite{ma2024mgptfuzz} leverages large language models to extract specification knowledge and generate stateful black-box test sequences against physical Matter devices. It explores protocol state without firmware access but lacks execution visibility and cannot guide mutations toward unexercised vendor code. \textsc{MatterGuard}~\cite{ma2025matterguard} evaluates specification conformance by testing virtual devices compiled from the reference Matter SDK, which uncovers discrepancies in the common stack but excludes proprietary vendor extensions deployed in production firmware. Maugeri~\cite{Maugeri24} sketches stateful Matter fuzzing without large-scale evaluation.
Beyond fuzzing, MaDoS~\cite{zohdi2026mados} demonstrates denial-of-service and impersonation attacks by exploiting unauthenticated status reports during PASE/CASE session establishment and device discovery. At the ecosystem and application layer, UMCCI Checker~\cite{wang2025hidden} audits user-facing Matter controller interfaces for access-control and fabric-management flaws via GUI automation. Unlike black-box fuzzers, SDK conformance checkers, and controller analyses, \textsc{MatterProbe} performs code-directed, coverage-guided greybox fuzzing directly on stripped production firmware to uncover vulnerabilities inside vendor-specific device logic.

\paragraph{\textbf{Binary Code Similarity and Monolithic Firmware Analysis}} Disaggregating statically linked microcontroller firmware is challenging because application logic, SDKs, and RTOS kernels interleave without symbols, while instruction layouts vary across compilers and optimizations. Previous static analysis frameworks such as \textsc{Taie}~\cite{huang2024taie} and \textsc{Shimware}~\cite{gustafson2023shimware} address function boundary recovery and retrofitting in monolithic binaries, while \textsc{argXtract}~\cite{sivakumaran2021argxtract} extracts configuration parameters from stripped ARM Cortex-M firmware. In parallel, machine-learning-based Binary Code Similarity Detection (BCSD)~\cite{marcelli2022binarysimilarity} maps binary functions into semantic embedding spaces to match known code across architectures and build settings. Notably, \textsc{HermesSim}~\cite{he2024hermessim} introduces Semantics-Oriented Graphs (SOGs) over lifted P-code with multi-head attention pooling to capture instruction data, control, and effect relations for cross-architecture 1-day vulnerability retrieval. Whereas BCSD systems retrieve known functions, \textsc{MatterProbe} repurposes SOG embeddings for Out-of-Distribution (OOD) detection, filtering known SDK and RTOS routines to isolate unseen vendor-specific functions as fuzzing targets.

\paragraph{\textbf{Embedded Firmware Rehosting}} Rehosting models on-chip peripherals, MMIO registers, and interrupts for dynamic firmware analysis without physical hardware~\cite{scharnowski2022fuzzware}. High-Level Emulation (HLE) frameworks such as \textsc{HALucinator}~\cite{clements2020halucinator} locate Hardware Abstraction Layer (HAL) functions via library matching and replace them with host-side handlers. However, HLE depends on recognizable HAL boundaries and lacks the deterministic, low-latency interrupt handling required by multi-stack Matter firmware. Automated MMIO-modeling frameworks such as \textsc{P2IM}~\cite{feng2020p2im} and \textsc{Fuzzware}~\cite{scharnowski2022fuzzware} infer peripheral behaviors from memory-access patterns to fuzz bare-metal binaries, but do not natively support complete, multi-transport Matter networking (BLE commissioning alongside IPv6/Wi-Fi/Thread CASE sessions). \textsc{MatterProbe} bridges this gap by extending Renode with virtualized radio/network bridges and peripheral models for ARM (nRF) and RISC-V (ESP32) Matter platforms.

\paragraph{\textbf{Directed and Stateful Greybox Fuzzing}} Conventional coverage-guided fuzzers maximize global code exploration, spending substantial budget on heavily tested parser and SDK routines. \textsc{AFLGo}~\cite{bohme2017directed} pioneered directed greybox fuzzing, steering search toward predefined target basic blocks using static call-graph and control-flow-graph distances with a simulated-annealing power schedule. However, applying \textsc{AFLGo} directly to Matter firmware fails due to session statefulness, AES-CCM encryption, and strict TLV message framing. \textsc{MatterProbe} adapts binary-level \textsc{AFLGo} distance guidance to rehosted Matter devices by pairing OOD-derived target selection with synchronized controller-emulator snapshotting, pre-encryption TLV AST mutation, and emulator-level memory and invariant oracles.

\section{Conclusion}
\label{sec:conclusion}

While the open-source Matter SDK undergoes continuous security testing and formal certification, the proprietary application logic added by commercial device manufacturers lies outside the functional scope of standard CSA compliance checks.
In this paper, we presented \textsc{\algo}, an automated framework for isolating and fuzzing vendor-specific logic directly in stripped production Matter firmware.
By formulating vendor code identification as an Out-of-Distribution detection problem over Semantics-Oriented Graphs, \textsc{\algo} separates custom vendor functions from interleaved SDK and RTOS components with up to 0.967 AUROC.
Paired with full-system rehosting in \texttt{Renode}, synchronized controller-emulator snapshotting, and structure-aware pre-encryption TLV fuzzing, \textsc{\algo} successfully executed 11 commercial Matter products across four SoCs and uncovered 9 previously unknown memory-corruption vulnerabilities, which we responsibly disclosed to corresponding vendors.
These results demonstrate that targeted, firmware-level greybox fuzzing is essential to closing the assurance gap between standardized IoT protocol specifications and real-world commercial deployments.

%
\IEEEpeerreviewmaketitle

\bibliographystyle{plainurl}
\bibliography{ref}


\appendix
\renewcommand{\thesection}{\Alph{section}}
\renewcommand{\thesubsection}{\Alph{subsection}}

\subsection{ESP and NRF Platforms Selection}
\label{sec:appendix-platform-selection}

\begin{table*}[h] 
    \centering  
    \footnotesize
    \caption{Distribution of SoCs, hardware architectures, and operating systems identified in Matter firmware from the DCL.
    \emph{SoC / Family}: the SoC;
    \emph{Products}: Number of unique products based on the SoC;
    \emph{Part}: Percentage of \emph{products};
    \emph{Images}: Number of firmware images, including different versions.
    \emph{OS / RTOS}: Operating System.
    }
    \label{tab:matter-soc-distribution}  
    \begin{tabular}{llrrlll}
    \toprule                                       
    \textbf{SoC / Family} & \textbf{Products} & \textbf{Part} & \textbf{Images} & \textbf{Sample vendors} & \textbf{OS / RTOS} \\                                 
    \midrule           
    Nordic nRF52840  & 27 & 38.0\,\% & 31 & Tridonic, Yale, Siegenia, Dendo & Zephyr OS \\
    Espressif ESP32-C6                    & 9  & 12.7\,\% & 17 & Brighter Lighting, LeTianPai, WAGO & FreeRTOS \\         
    Silicon Labs EFR32MG24        & 6  & 8.5\,\%  & 17 & Aqara (U200/U300/U500 locks, Hub) & FreeRTOS \\
    
    Nordic nRF5340               & 5  & 7.0\,\%  & 9  & Kwikset, Level Home, Skylux, Zimi & Zephyr OS \\      
    Espressif ESP32-H2           & 5  & 7.0\,\%  & 9  & Onvis, SmartSetup, Alre & FreeRTOS \\   
    Espressif ESP32-C3            & 4  & 5.6\,\%  & 4  & ODELIC, Innovation Matters & FreeRTOS \\
    NXP K32W061                    & 2  & 2.8\,\%  & 2  & Aqara (P2 sensors) & FreeRTOS \\           
    Rafael Micro RT58x              & 2  & 2.8\,\%  & 2  & Rafael, ShinDong A ES & RT58x SDK \\                                 
    Realtek RTL8710C               & 2  & 2.8\,\%  & 2  & xCREAS & FreeRTOS \\                               
    Beken BK7231N                  & 1  & 1.4\,\%  & 3  & Tuya & FreeRTOS / TuyaOS \\                  
    Espressif ESP32-S3                & 1  & 1.4\,\%  & 2  & Eberle & FreeRTOS \\                          
    InnoPhase INP2045         & 1  & 1.4\,\%  & 1  & InnoPhase IOT & FreeRTOS \\                   
    Silicon Labs EFR32 & 1  & 1.4\,\%  & 2  & Bosch & FreeRTOS \\                                       
    \midrule          
    Unknown \textit{(stripped)}  & 5  & 7.0\,\%  & 5  & ThirdReality, Xiaomi & -- \\                                             
    \midrule       
    \textbf{Total}         & \textbf{71} & \textbf{100.0\,\%} & \textbf{106} & & \\                                                 
    \bottomrule                                  
    \end{tabular}                                    
\end{table*}

We select ESP and NRF platforms based on firmware analysis in Matter DCL.
Matter Distributed Compliance Ledger (DCL) organizes the information on certified Matter products into several schemas.
The \emph{Vendor} schema identifies the manufacturer; the \emph{Device Model} schema maps a vendor identifier (\emph{Vendor ID}, VID) and a product identifier (\emph{Product ID}, PID) to a device model; the \emph{PAA} schema contains information on \emph{Product Attestation Authorities}; and the \emph{Device Software Version Model} schema describes released software versions, including their compliance declaration, firmware digest, and the URL of the corresponding OTA image.
We retrieved the complete block history of the DCL and extracted the referenced HTTPS URLs from the associated data using regular expressions.
A Python script then automatically downloaded the corresponding resources, most of which were OTA firmware images.
From the images identified as unencrypted, we extracted the individual firmware components, including the MCUboot bootloader, the application code, and, when present, the radio coprocessor firmware.
Table~\ref{tab:matter-soc-distribution} shows obtained results.
We find that Nordic and ESP platforms underpin $45.07\%$ and $26.76\%$ of the considered products, respectively, \ie $71.83\%$ of the devices combined.
Since supporting each additional hardware platform requires substantial effort, particularly for rehosting (Section~\ref{sec:firmware-rehosting}), our proof of concept focuses on these two platforms.

\subsection{Training Dataset Applications}
\label{sec:training-dataset-apps}

\begin{table*}[h]
\centering
\caption{Applications included in the training set}
\label{tab:training-dataset-apps}
\begin{tabularx}{\linewidth}{lllX}
\toprule
\textbf{Platform} & \textbf{Application Name}                       & \textbf{Key Functionality} & \textbf{URL}                                                                                             \\
\midrule
ESP               & light                                   & Matter                     & \url{https://github.com/espressif/esp-matter/tree/main/examples/light}                    \\
ESP               & light\_switch                           & Matter                     & \url{https://github.com/espressif/esp-matter/tree/main/examples/light\_switch}            \\
ESP               & door\_lock                              & Matter                     & \url{https://github.com/espressif/esp-matter/tree/main/examples/door\_lock}               \\
ESP               & generic\_switch                         & Matter                     & \url{https://github.com/espressif/esp-matter/tree/main/examples/generic\_switch}          \\
ESP               & sensors                                 & Matter                     & \url{https://github.com/espressif/esp-matter/tree/main/examples/sensors}                  \\
ESP               & room\_air\_conditioner                  & Matter                     & \url{https://github.com/espressif/esp-matter/tree/main/examples/room\_air\_conditioner}   \\
ESP               & all\_device\_types\_app                 & Matter                     & \url{https://github.com/espressif/esp-matter/tree/main/examples/all\_device\_types\_app}  \\
ESP               & icd\_app                                & Matter                     & \url{https://github.com/espressif/esp-matter/tree/main/examples/icd\_app}                 \\
ESP               & refrigerator                            & Matter                     & \url{https://github.com/espressif/esp-matter/tree/main/examples/refrigerator}             \\
ESP               & ota\_provider                            & Matter                     & \url{https://github.com/espressif/esp-matter/tree/main/examples/ota_provider}             \\
\midrule
nRF               & light\_bulb      						& Matter                     & \url{https://github.com/nrfconnect/sdk-nrf/tree/v2.6-branch/samples/matter/light\_bulb}      \\
nRF               & light\_switch    						& Matter                     & \url{https://github.com/nrfconnect/sdk-nrf/tree/v2.6-branch/samples/matter/light\_switch}    \\
nRF               & lock             						& Matter                     & \url{https://github.com/nrfconnect/sdk-nrf/tree/v2.6-branch/samples/matter/lock}             \\
nRF               & smoke\_co\_alarm 						& Matter                     & \url{https://github.com/nrfconnect/sdk-nrf/tree/v2.6-branch/samples/matter/smoke\_co\_alarm} \\
nRF               & template         						& Matter                     & \url{https://github.com/nrfconnect/sdk-nrf/tree/v2.6-branch/samples/matter/template}         \\
nRF               & thermostat       						& Matter                     & \url{https://github.com/nrfconnect/sdk-nrf/tree/v2.6-branch/samples/matter/thermostat}       \\
nRF               & window\_covering 						& Matter                     & \url{https://github.com/nrfconnect/sdk-nrf/tree/v2.6-branch/samples/matter/window\_covering} \\

\bottomrule
\end{tabularx}
\end{table*}

Table~\ref{tab:training-dataset-apps} summarizes the training dataset (detailed in Section~\ref{sec:id_reference}), listing the underlying platform, key functionality, and URL for each included application.

\subsection{Evaluation Dataset Applications}
\label{sec:evaluation-dataset-apps}

\begin{table*}[h]
\centering
\caption{Applications included in the evaluation set}
\label{tab:evaluation-dataset-apps}
\begin{tabularx}{\linewidth}{lllX}
\toprule
\textbf{Platform} & \textbf{Application Name}                       & \textbf{Key Functionality} & \textbf{URL}                                                                                             \\
\midrule
ESP               & mfg\_test\_app                                  & Matter                     & \url{https://github.com/espressif/esp-matter/tree/main/examples/mfg\_Eval\_app}                                \\
ESP               & https\_request                                  & HTTPS/TCP                  & \url{https://github.com/espressif/esp-idf/tree/master/examples/protocols/https\_request}                       \\
ESP               & ot\_cli                                         & OpenThread                 & \url{https://github.com/espressif/esp-idf/tree/master/examples/openthread/ot\_cli}                             \\
ESP               & native\_ota\_example                            & OTA                        & \url{https://github.com/espressif/esp-idf/tree/master/examples/system/ota/native\_ota\_example}                \\
ESP               & on\_off\_light                                  & Zigbee                     & \url{https://github.com/espressif/esp-zigbee-sdk/tree/main/examples/home\_automation\_devices/on\_off\_light}  \\
ESP               & on\_off\_switch                                 & Zigbee                     & \url{https://github.com/espressif/esp-zigbee-sdk/tree/main/examples/home\_automation\_devices/on\_off\_switch} \\
ESP               & hello\_world                                    & TensorFlow Lite            & \url{https://github.com/espressif/esp-tflite-micro/tree/main/examples/hello\_world}                            \\
ESP               & micro\_speech                                   & TensorFlow Lite            & \url{https://github.com/espressif/esp-tflite-micro/tree/main/examples/micro\_speech}                           \\
\midrule
nRF               & pump-app                 & Matter                     & \url{https://github.com/nrfconnect/sdk-nrf/tree/main/modules/lib/matter/examples/pump-app}                     \\
nRF               & cli                      & OpenThread                 & \url{https://github.com/nrfconnect/sdk-nrf/tree/main/nrf/samples/openthread/cli}                               \\
nRF               & peripheral\_lbs          & Bluetooth LE               & \url{https://github.com/nrfconnect/sdk-nrf/tree/main/nrf/samples/bluetooth/peripheral\_lbs}                    \\
nRF               & peripheral\_uart         & Bluetooth LE               & \url{https://github.com/nrfconnect/sdk-nrf/tree/main/nrf/samples/bluetooth/peripheral\_uart}                   \\
nRF               & echo\_client             & TCP/IP                     & \url{https://github.com/nrfconnect/sdk-nrf/tree/main/zephyr/samples/net/sockets/echo\_client} \\
\bottomrule
\end{tabularx}
\end{table*}

Table~\ref{tab:evaluation-dataset-apps} summarizes the evaluation dataset (detailed in Section~\ref{sec:vendor-logic-eval-dataset}), listing the underlying platform, key functionality, and URL for each included application.

\end{document}